\documentclass[conference]{IEEEtran}
\usepackage[T1]{fontenc}
\usepackage{amsmath,amssymb,bm,booktabs,graphicx,cite}
\usepackage{algorithm,algorithmic}
\usepackage{tikz}
\usetikzlibrary{arrows.meta}
\makeatletter\renewcommand{\ALC@linenodelimiter}{:\hspace{0.55em}}\makeatother
\newcommand{\amark}[1]{\tikz[remember picture,overlay]\coordinate (#1) at (0,0.55ex);}
\usepackage[hidelinks]{hyperref}
\newcommand{\C}{\mathbb C}
\newcommand{\R}{\mathbb R}
\newcommand{\diag}{\operatorname{diag}}
\newcommand{\rank}{\operatorname{rank}}
\newcommand{\clip}{\operatorname{clip}}
\newcommand{\vect}[1]{\boldsymbol{#1}}
\newcommand{\W}{\mathbf W}
\newcommand{\G}{\mathbf G}
\newcommand{\T}{\mathbf T}
\begin{document}
\title{SIC-Constrained Max--Min Beamforming for\\ Cooperative Double-RIS Downlink NOMA}

\author{\IEEEauthorblockN{Chabalala S. Chabalala\IEEEauthorrefmark{1},~\IEEEmembership{Member,~IEEE} Kingsley A. Ogudo\IEEEauthorrefmark{1}, and
Zhen Gao\IEEEauthorrefmark{3}}
\IEEEauthorblockA{\IEEEauthorrefmark{1}School of Electrical \& Information Engineering,
University of the Witwatersrand, Johannesburg, South Africa}
\IEEEauthorblockA{\IEEEauthorrefmark{2}Department of Electrical \& Electronic Engineering Technology, University of Johannesburg, Johannesburg, South Africa}
\IEEEauthorblockA{\IEEEauthorrefmark{3}Advanced Research Institute of Multidisciplinary Science, Beijing Institute of Technology, Beijing, China}
Email: \{chabalala.chabalala@wits.ac.za\IEEEauthorrefmark{1}, kingsleyo@uj.ac.za\IEEEauthorrefmark{2},
gaozhen16@bit.edu.cn\IEEEauthorrefmark{3}\}
}% 

%\author{\IEEEauthorblockN{[Author Name(s)]}
%\IEEEauthorblockA{[Department], [Institution], [City], [Country]\\
%{[e-mail address]}}}
\maketitle

\begin{abstract}
Two cooperating reconfigurable intelligent surfaces can serve users whose direct links to the base station are blocked, but it is unclear when non-orthogonal multiple access benefits from such cooperative reflections. This paper designs max--min fair downlink non-orthogonal multiple access aided by two surfaces, modeling single and both ordered double reflections and requiring every intended and successive-interference-cancellation decoder to support the common rate. The precoders are updated through a weighted mean-square-error reformulation, and the surface phases through an angle-domain majorizer that preserves unit modulus and yields convex second-order cone subproblems, so that the common rate never decreases. The proposed curvature-backtracking rule raises the attained common rate by 12.7\% over the plain majorizer, and each surface update takes about 2~ms, compared with about 5~s for semidefinite relaxation. We show analytically that, for rank-one reflected channels, fixed-pair non-orthogonal access saturates, for two or more user pairs, at a rate set only by the number of pairs and that, for identical user gains, time-division access strictly outperforms it. In a line-of-sight-dominant deployment, the design outperforms spatial-division access and per-slot-reconfigured time-division access by 4\% and 12\% at 20~dBm, respectively, whereas time-division access is superior at low power or when the double reflection dominates, and spatial-division access at high power. Ignoring the double reflection costs up to 11\% of the common rate.
\end{abstract}

\section{Introduction}
Reconfigurable intelligent surfaces (RISs) reshape the propagation environment by controlling the phases of impinging waves~\cite{Wu2021IRSTutorial}. When the base station (BS)--user links are blocked, RISs near the BS and near the users create single-reflection links and an inter-RIS double-reflection link whose cooperative gain grows with the product of the two apertures~\cite{han,zheng}. In downlink non-orthogonal multiple access (NOMA), the RIS phases affect not only the intended reception but also the successive interference cancellation (SIC) that a strong user performs on the stream of its partner. Under a max--min fairness objective, the weakest of these decoders determines the common rate. Building on joint active and passive beamforming~\cite{wu}, Mu \emph{et al.}~\cite{mu} added SIC decoding-rate constraints to multiple-input single-output (MISO) sum-rate maximization, and Yang \emph{et al.}~\cite{yangfair} maximized the minimum decoding signal-to-interference-plus-noise ratio (SINR) via semidefinite relaxation (SDR). For cooperative surfaces, Han \emph{et al.}~\cite{han} derived the power scaling of double reflection under line-of-sight (LoS) links, Zheng \emph{et al.}~\cite{zheng} maximized the minimum uplink SINR with single and double reflections, and Han \emph{et al.}~\cite{Han2022DoubleIRSLoS} showed that LoS double-RIS channels have rank at most two and may degenerate to rank one. Double-RIS NOMA has been optimized for the downlink sum rate~\cite{liu} and the uplink transmit power~\cite{Ma2023DoubleCoopRIS}. The max--min weighted minimum mean-square error (WMMSE) epigraph~\cite{Razaviyayn2013MaxMin,shi} and majorization--minimization (MM) phase updates~\cite{Sun2017MM,Song2015Sequences,Pan2020Multicell} are established design tools. Moreover, NOMA is not universally efficient in multi-antenna systems~\cite{Clerckx2021NOMA,Mao2018RSMA}, and time-division multiple access (TDMA) can outperform NOMA in RIS-aided systems~\cite{Zheng2020NOMAorOMA}, particularly when the RIS is reconfigured in every time slot~\cite{Chen2023WPMEC}.

These works optimize the sum rate or power, consider a single surface, or omit SIC feasibility. To the best of our knowledge, max--min downlink NOMA with two cooperating surfaces and guaranteed SIC feasibility has not been studied, and it remains unclear when fixed-pair NOMA should be abandoned in the rank-deficient cascades of LoS double-RIS deployments. We fix the user pairs and decoding orders and assume perfect cascaded channel state information (CSI), which can be acquired as in~\cite{Zheng2021DoubleIRSCE}. The main contributions are as follows.
\begin{itemize}
\item We develop a complete downlink model with single and both ordered double reflections and explicit SIC decoding, and formulate SIC-constrained max--min beamforming in which every intended and SIC decoder must support the common rate.
\item We propose a solution framework that combines a WMMSE minorizer for the precoders with exact per-RIS affine channel representations and an angle-domain MM update whose global diagonal majorizer keeps the coefficients exactly unit-modulus; curvature backtracking accelerates convergence, and each RIS update takes milliseconds rather than the seconds of lifted SDR.
\item We show analytically that fixed-pair NOMA saturates under rank-one cascades with two or more pairs at a common rate that depends only on the number of pairs and that, for identical gains, TDMA strictly outperforms it at every signal-to-noise ratio (SNR), and we validate both results in a Rician deployment.
\end{itemize}
The rest of this paper is organized as follows. Section~II presents the system model and problem formulation, Section~III develops the solution framework, Section~IV analyzes rank-one cascades, Section~V presents numerical results, and Section~VI concludes the paper.

\emph{Notation:} Bold lowercase (uppercase) letters denote vectors (matrices); $\C$ and $\R$ are the complex and real fields; $(\cdot)^T$, $(\cdot)^*$, and $(\cdot)^H$ are the transpose, conjugate, and conjugate transpose; $[\mathbf A]_{n,m}$ and $[\vect a]_n$ are the $(n,m)$th entry of $\mathbf A$ and the $n$th entry of $\vect a$; $\odot$ is the Hadamard product; $e^{\mathrm j\vect\delta}$ has entries $e^{\mathrm j\delta_n}$ with $\mathrm j=\sqrt{-1}$; $\diag(\vect v)$ is the diagonal matrix with $\vect v$ on its diagonal; $\|\cdot\|$ and $\|\cdot\|_F$ are the Euclidean and Frobenius norms; $\Re\{\cdot\}$, $\Im\{\cdot\}$, and $\angle(\cdot)$ are the real part, imaginary part, and phase; $\mathcal{CN}(0,\sigma^2)$ is the circularly symmetric complex Gaussian distribution; $\clip_{[a,b]}(x)=\min\{\max\{x,a\},b\}$; and $\rank(\cdot)$, $\lceil\cdot\rceil$, and $O(\cdot)$ are the rank, ceiling, and asymptotic order.

\begin{figure}[t]
\centering\includegraphics[width=0.86\columnwidth]{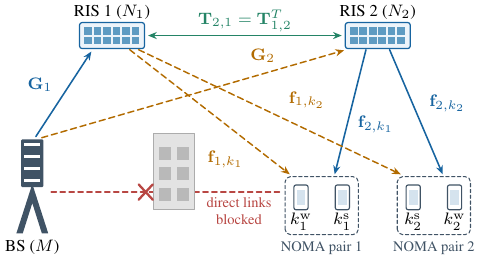}
\caption{Double-RIS downlink NOMA. Solid (dashed) arrows are Rician (Rayleigh) links; box $g$ is NOMA pair $g$, and $k_g\in\{k_g^{\rm w},k_g^{\rm s}\}$ is its weak or strong user.}\label{fig:system}
\end{figure}
\section{System Model and Problem Formulation}
\subsection{Network and Channel Model}
Consider the downlink system in Fig.~\ref{fig:system}, in which a BS with $M$ antennas serves $K=2G$ single-antenna users, indexed by $k\in\mathcal K=\{1,\ldots,K\}$. All direct BS--user links are blocked, and two RISs, indexed by $r\in\{1,2\}$, provide alternative routes: RIS~1 is deployed near the BS and RIS~2 near the users. RIS $r$ has $N_r$ passive elements indexed by $n$, and $\bar r=3-r$ denotes the other RIS. The reflection coefficients of RIS $r$ are collected in $\vect v_r=[v_{r,1},\ldots,v_{r,N_r}]^T$, where $v_{r,n}=e^{\mathrm j\theta_{r,n}}$ and $\theta_{r,n}\in[0,2\pi)$ is the phase shift of element $n$, and the reflection matrix is $\vect\Theta_r=\diag(\vect v_r)$.

Let $\G_r\in\C^{N_r\times M}$, $\vect f_{r,k}\in\C^{N_r}$, and $\T_{\bar r,r}\in\C^{N_{\bar r}\times N_r}$ denote the channels from the BS to RIS $r$, from RIS $r$ to user $k$, and from RIS $r$ to RIS $\bar r$, respectively, where reciprocity implies $\T_{1,2}=\T_{2,1}^T$. Each of these links is represented by a matrix $\mathbf Z\in\{\G_r,\vect f_{r,k}^T,\T_{2,1}\}$ whose entry between transmit element $m$ and receive element $n$ is
\begin{equation}\label{eq:link}
[\mathbf Z]_{n,m}=\sqrt{\varepsilon C_0\ell_{n,m}^{-\alpha}}\Big(\sqrt{\tfrac{\kappa}{1+\kappa}}\,e^{-\mathrm j2\pi \ell_{n,m}/\lambda}+\sqrt{\tfrac{1}{1+\kappa}}\,\tilde z_{n,m}\Big),
\end{equation}
where $\ell_{n,m}$ is the distance between the two elements, $C_0$ is the path gain at 1~m, $\alpha$ is the path-loss exponent, $\kappa$ is the Rician factor, $\lambda$ is the wavelength, $\tilde z_{n,m}\sim\mathcal{CN}(0,1)$ are independent non-LoS components, and $\varepsilon\in(0,1]$ is an additional blockage attenuation; the elementwise distances retain the spherical wavefront. The near links $\G_1$ and $\vect f_{2,k}$ and the inter-RIS link $\T_{2,1}$ are LoS-dominant ($\kappa>0$, $\varepsilon=1$), whereas the far links $\G_2$ and $\vect f_{1,k}$ are Rayleigh ($\kappa=0$) with $\varepsilon=10^{-\zeta/10}$, where $\zeta\ge0$ is the extra far-link loss in decibels.

Adopting the row convention $\vect h_k^T\vect x$ for a transmitted vector $\vect x$, the effective channel $\vect h_k\in\C^M$ of user $k$ is
\begin{equation}\label{eq:channel}
\begin{split}
\vect h_k^T={}&\textstyle\sum_{r=1}^{2}\vect f_{r,k}^{T}\vect\Theta_r\G_r
+\vect f_{2,k}^{T}\vect\Theta_2\T_{2,1}\vect\Theta_1\G_1\\
&+\vect f_{1,k}^{T}\vect\Theta_1\T_{1,2}\vect\Theta_2\G_2 .
\end{split}
\end{equation}
The first term collects the two single reflections, and the last two terms correspond to the double-reflection routes BS$\to$RIS~1$\to$RIS~2$\to k$ and BS$\to$RIS~2$\to$RIS~1$\to k$, respectively. Reflections of higher order are neglected owing to their multiplicative path loss.

\subsection{Transmission and SIC Decoding}
The users are grouped into $G$ NOMA pairs. Pair $g\in\mathcal G=\{1,\ldots,G\}$ comprises a weak user $k_g^{\rm w}$ and a strong user $k_g^{\rm s}$, and $\mathcal K_{-g}$ denotes the set of users outside pair $g$. The BS transmits the superposition
\begin{equation}\label{eq:tx}
\vect x=\textstyle\sum_{i\in\mathcal K}\vect w_ix_i,
\end{equation}
where $x_i\sim\mathcal{CN}(0,1)$ is the independent symbol intended for user $i$, $\vect w_i\in\C^M$ is its precoder, and $\W=[\vect w_1,\ldots,\vect w_K]$ satisfies the power budget $\|\W\|_F^2\le P$. User $k$ receives $y_k=\vect h_k^T\vect x+n_k$, where $n_k\sim\mathcal{CN}(0,\sigma^2)$ is the additive noise.

Within pair $g$, the weak user decodes its own stream, whereas the strong user first decodes and cancels stream $k_g^{\rm w}$ and then decodes its own stream; the streams of other pairs are treated as noise. Let $I_k^{-g}=\sum_{j\in\mathcal K_{-g}}|\vect h_k^T\vect w_j|^2$ denote the inter-pair interference at user $k$ of pair $g$. With the shorthand $\mathrm w=k_g^{\rm w}$ and $\mathrm s=k_g^{\rm s}$ in the subscripts, the SINRs of the three decoding steps of pair $g$ are
\begin{align}
\gamma_g^{\rm w\to w}&=\frac{|\vect h_{\rm w}^T\vect w_{\rm w}|^2}{|\vect h_{\rm w}^T\vect w_{\rm s}|^2+I_{\rm w}^{-g}+\sigma^2},\label{eq:sinr_ww}\\
\gamma_g^{\rm s\to w}&=\frac{|\vect h_{\rm s}^T\vect w_{\rm w}|^2}{|\vect h_{\rm s}^T\vect w_{\rm s}|^2+I_{\rm s}^{-g}+\sigma^2},\label{eq:sinr_sw}\\
\gamma_g^{\rm s\to s}&=\frac{|\vect h_{\rm s}^T\vect w_{\rm s}|^2}{\eta|\vect h_{\rm s}^T\vect w_{\rm w}|^2+I_{\rm s}^{-g}+\sigma^2},\label{eq:sinr_ss}
\end{align}
where $\eta\in[0,1]$ is the residual-SIC fraction; perfect SIC ($\eta=0$) is assumed in the main design. Because stream $k_g^{\rm w}$ must be decoded by both users of pair $g$, the achievable rates of the pair are
\begin{equation}\label{eq:rates}
\begin{split}
R_g^{\rm w}&=\min\{\log_2(1+\gamma_g^{\rm w\to w}),\log_2(1+\gamma_g^{\rm s\to w})\},\\
R_g^{\rm s}&=\log_2(1+\gamma_g^{\rm s\to s}).
\end{split}
\end{equation}
In a unified form, let $\mathcal D=\bigcup_g\{(k_g^{\rm w},k_g^{\rm w}),(k_g^{\rm s},k_g^{\rm w}),(k_g^{\rm s},k_g^{\rm s})\}$ denote the set of decoding tasks, with $D=|\mathcal D|=3G$, where task $d=(k,i)$ indicates that user $k$ decodes stream $i$. Then,
\begin{equation}\label{eq:sinr}
\gamma_d=\frac{|\vect h_k^T\vect w_i|^2}{\sigma^2+\sum_{j\ne i}m_{d,j}|\vect h_k^T\vect w_j|^2},
\end{equation}
where the interference weights are $m_{d,j}=1$, except $m_{(k_g^{\rm s},k_g^{\rm s}),k_g^{\rm w}}=\eta$, so that \eqref{eq:sinr} reproduces \eqref{eq:sinr_ww}--\eqref{eq:sinr_ss} for every task.

\subsection{Problem Formulation}
The design maximizes the minimum rate over all users, i.e., $\min_g\min\{R_g^{\rm w},R_g^{\rm s}\}$. By \eqref{eq:rates} and \eqref{eq:sinr}, this objective equals $\min_{d\in\mathcal D}\log_2(1+\gamma_d)$, and its epigraph form with the common rate $t$ is
\begin{equation}\label{eq:P1}
\begin{split}
\text{(P1)}\ \max_{\W,\vect v_1,\vect v_2,t\ge0}\ &t\\
\text{s.t.}\ &t\ln2\le\ln(1+\gamma_d),\ \ d\in\mathcal D,\\
&\|\W\|_F^2\le P,\ \ |v_{r,n}|=1\ \forall r,n.
\end{split}
\end{equation}
The constraints for the tasks $(k_g^{\rm s},k_g^{\rm w})$ guarantee SIC feasibility: a design that omits them may assign a weak-user rate that the strong user cannot decode and cancel. Problem (P1) is nonconvex for three reasons: the SINRs are coupled fractional functions of $\W$; the effective channel \eqref{eq:channel} is bilinear in $(\vect v_1,\vect v_2)$ owing to the double reflections; and the unit-modulus constraints define a nonconvex set.

\section{Solution Framework}
Problem (P1) is solved by block coordinate ascent over $\W$, $\vect v_1$, and $\vect v_2$. Each block is updated by the MM principle~\cite{Sun2017MM}: the rate $\ln(1+\gamma_d)$ of every task is replaced by a lower bound (minorizer) that is tight at the current point, the resulting convex subproblem is solved, and the update is retained only if the true common rate does not decrease.

\subsection{Precoder Update via WMMSE}
For task $d=(k,i)$, let $z_{d,j}=\vect h_k^T\vect w_j$ and $T_d=\sigma^2+\sum_jm_{d,j}|z_{d,j}|^2$, with $m_{d,i}=1$. A scalar receiver $\mu_d\in\C$ estimates $x_i$ as $\mu_d^*y_k$ after the prescribed cancellation, with the mean-square error (MSE)
\begin{equation}\label{eq:mse}
e_d=|\mu_d|^2T_d-2\Re\{\mu_d^*z_{d,i}\}+1.
\end{equation}
For an MSE weight $u_d>0$, define $\xi_d=u_de_d-\ln u_d-1$. The optimal receiver and weight are $\mu_d^\star=z_{d,i}/T_d$ and $u_d^\star=T_d/(T_d-|z_{d,i}|^2)$, and substituting them yields the rate--MSE identity
\begin{equation}\label{eq:wmmse}
\min_{\mu_d,\,u_d>0}\xi_d=-\ln(1+\gamma_d).
\end{equation}
Hence, for any fixed $(\mu_d,u_d)$, $-\xi_d$ is a lower bound on $\ln(1+\gamma_d)$, and this bound is tight when $(\mu_d,u_d)$ are computed at the current point~\cite{shi,Razaviyayn2013MaxMin}. With $(\mu_d,u_d)$ computed at the current precoder $\W^0$ and fixed phases, the precoder subproblem over the candidate $\mathbf X$ is
\begin{equation}\label{eq:PW}
\begin{split}
\text{(P-W)}\ \max_{\mathbf X,\,t\ge0}\ &t-\rho_W\|\mathbf X-\W^0\|_F^2\\
\text{s.t.}\ &\xi_d(\mathbf X)+t\ln2\le0,\ \ d\in\mathcal D,\ \ \|\mathbf X\|_F^2\le P,
\end{split}
\end{equation}
where $\rho_W>0$ is a proximal weight that makes the solution unique. Since $e_d$ in \eqref{eq:mse} is convex quadratic in the precoders, (P-W) is a second-order cone program (SOCP).

\subsection{Exact Per-RIS Affine Representation}
When RIS $\bar r$ is fixed, \eqref{eq:channel} is affine in $\vect v_r$, i.e.,
\begin{equation}\label{eq:affine}
\vect h_k^T=\vect a_{k,r}^T+\vect v_r^T\mathbf C_{k,r},\quad \vect a_{k,r}^T=\vect f_{\bar r,k}^T\vect\Theta_{\bar r}\G_{\bar r},
\end{equation}
\begin{equation}\label{eq:Cblock}
\begin{split}
\mathbf C_{k,r}={}&\diag\!\big(\vect f_{r,k}+\T_{\bar r,r}^T\vect\Theta_{\bar r}\vect f_{\bar r,k}\big)\G_r\\
&+\diag(\vect f_{r,k})\T_{r,\bar r}\vect\Theta_{\bar r}\G_{\bar r}.
\end{split}
\end{equation}
The three terms in \eqref{eq:Cblock} correspond to the single reflection via RIS $r$, the double route in which RIS $r$ is the first surface, and the double route in which RIS $r$ is the second surface. Let $a_{d,j}=\vect a_{k,r}^T\vect w_j$ and $\vect b_{d,j}=\mathbf C_{k,r}\vect w_j$, so that $z_{d,j}=a_{d,j}+\vect v_r^T\vect b_{d,j}$. Substituting into \eqref{eq:mse} gives the quadratic form $\xi_d(\vect v_r)=\vect v_r^H\mathbf A_d\vect v_r+2\Re\{\vect v_r^H\vect q_d\}+\xi_d^{\rm c}$, where $\xi_d^{\rm c}$ is independent of $\vect v_r$ and
\begin{align}
\mathbf A_d&=u_d|\mu_d|^2\textstyle\sum_jm_{d,j}\vect b_{d,j}^*\vect b_{d,j}^T,\label{eq:Ad}\\
\vect q_d&=u_d|\mu_d|^2\textstyle\sum_jm_{d,j}\vect b_{d,j}^*a_{d,j}-u_d\mu_d\vect b_{d,i}^*,\label{eq:qd}
\end{align}
in which $\mu_d$, rather than $\mu_d^*$, appears because the linear term is written as $\vect v_r^H\vect q_d$.

\subsection{Angular MM Update of the RIS Phases}
To preserve the unit modulus exactly, the update of RIS $r$ is parameterized by phase increments $\vect\delta\in\R^{N_r}$ as $\vect v_r^+=\vect v_r^0\odot e^{\mathrm j\vect\delta}$, where $\vect v_r^0$ is the current point. Let $A_{nm}=[\mathbf A_d]_{n,m}$, $q_n=[\vect q_d]_n$, $\phi_{nm}=\angle\big((v_{r,n}^0)^*A_{nm}v_{r,m}^0\big)$, and $\varphi_n=\angle\big((v_{r,n}^0)^*q_n\big)$, where the task index $d$ is omitted. Since $|v_{r,n}^+|=1$, the diagonal terms $A_{nn}$ do not depend on $\vect\delta$, and the MSE becomes
\begin{equation}\label{eq:xidelta}
\begin{split}
\xi_d(\vect\delta)={}&\varsigma_d+\textstyle\sum_{n<m}2|A_{nm}|\cos(\delta_m-\delta_n+\phi_{nm})\\
&+\textstyle\sum_n2|q_n|\cos(\varphi_n-\delta_n),
\end{split}
\end{equation}
where $\varsigma_d$ collects the terms independent of $\vect\delta$. Along any direction $\vect\nu\in\R^{N_r}$, the second derivative of the pair term $\{n,m\}$ is at most $2|A_{nm}|(\nu_m-\nu_n)^2\le4|A_{nm}|(\nu_n^2+\nu_m^2)$, and that of the linear term $n$ is at most $2|q_n|\nu_n^2$. Hence, $\nabla^2\xi_d(\vect\delta)\preceq\diag(\vect L_d)$ for every $\vect\delta$, where $\vect L_d=[L_{d,1},\ldots,L_{d,N_r}]^T$ and
\begin{equation}\label{eq:Ldn}
L_{d,n}=\max\big\{4\textstyle\sum_{m\ne n}|A_{nm}|+2|q_n|,\ L_{\min}\big\},
\end{equation}
with a small floor $L_{\min}>0$. By Taylor's theorem, the global angular majorizer
\begin{equation}\label{eq:major}
\xi_d(\vect\delta)\le\xi_d(\vect 0)+\vect p_d^T\vect\delta+\tfrac12\textstyle\sum_nL_{d,n}\delta_n^2
\end{equation}
holds for every $\vect\delta$, with equality of the value and the gradient at $\vect\delta=\vect 0$, where the gradient is
\begin{equation}\label{eq:pd}
\vect p_d=2\Im\{(\vect v_r^0)^*\odot(\mathbf A_d\vect v_r^0+\vect q_d)\}.
\end{equation}
Updating $(\mu_d,u_d)$ before each RIS update gives $\xi_d(\vect 0)=-\ln(1+\gamma_d^0)$, where $\gamma_d^0$ is the current SINR. Let $\widehat\xi_d^{\beta}(\vect\delta)$ denote the right-hand side of \eqref{eq:major} with $L_{d,n}$ scaled by a curvature factor $\beta\in(0,1]$. The passive subproblem with proximal weight $\rho_\theta>0$ and step bound $\Delta>0$ is
\begin{equation}\label{eq:Ptheta}
\begin{split}
\text{(P-}\theta_r\text{)}\ \max_{\vect\delta\in\R^{N_r},\,t\ge0}\ &t-\rho_\theta\|\vect\delta\|^2\\
\text{s.t.}\ &\widehat\xi_d^{\beta}(\vect\delta)+t\ln2\le0,\ d\in\mathcal D,\ |\delta_n|\le\Delta\ \forall n,
\end{split}
\end{equation}
which is an SOCP in $N_r+1$ variables whose exponentiated solution is exactly unit-modulus. From the Karush--Kuhn--Tucker (KKT) conditions, for given multipliers $\chi_d\ge0$ of the rate constraints, the solution decouples across elements as
\begin{equation}\label{eq:step}
\delta_n^\star=\clip_{[-\Delta,\Delta]}\!\Big(-\frac{\sum_d\chi_dp_{d,n}}{2\rho_\theta+\beta\sum_d\chi_dL_{d,n}}\Big),
\end{equation}
where $p_{d,n}=[\vect p_d]_n$; only the multipliers couple the elements.

\subsection{Curvature Backtracking}
Because each $L_{d,n}$ in \eqref{eq:Ldn} accumulates all $N_r-1$ couplings of element $n$, the majorizer is conservative, and \eqref{eq:step} shows that $\beta=1$ yields short steps. Curvature backtracking therefore applies the step-size principle of a line search to the curvature: each RIS update first tries its stored scale $\beta_r\in[\beta_{\min},1]$, accepts the step if the true common rate does not decrease, and otherwise multiplies $\beta$ by four until $\beta=1$. After acceptance, the next update of that RIS starts from $\max\{\beta/2,\beta_{\min}\}$, where $\beta_{\min}\in(0,1]$ is a floor. Since $\beta=1$ restores the global bound \eqref{eq:major}, at most $1+\lceil\log_4(1/\beta_{\min})\rceil$ trials are needed per update.

\subsection{Overall Algorithm, Convergence, and Complexity}
\begin{algorithm}[t]
\caption{Decoder-Aware Double-RIS Angular MM}\label{alg:mm}
\renewcommand{\algorithmicrepeat}{\amark{lpA}\textbf{repeat}}\renewcommand{\algorithmicuntil}{\amark{lpAe}\textbf{until}}
\renewcommand{\algorithmicdo}{\amark{lpB}\textbf{do}}\renewcommand{\algorithmicend}{\amark{lpBe}\textbf{end}}
\begin{algorithmic}[1]
\small
\STATE Initialize unit-modulus $\vect v_1,\vect v_2$ and a regularized zero-forcing $\W$; set the curvature scales $\beta_1=\beta_2=1$.
\REPEAT
\STATE Update $(\mu_d,u_d)$; solve (P-W); accept the solution if the common rate does not decrease.
\FOR{$r=1,2$}
\STATE Update $(\mu_d,u_d)$; form \eqref{eq:affine}--\eqref{eq:pd}; set $\beta\leftarrow\beta_r$.
\STATE \amark{lpC}Solve (P-$\theta_r$); if the true common rate decreases and $\beta<1$, set $\beta\leftarrow\min\{4\beta,1\}$ and repeat this step.\amark{lpCe}
\STATE Set $\vect v_r\leftarrow\vect v_r\odot e^{\mathrm j\vect\delta^\star}$ and $\beta_r\leftarrow\max\{\beta/2,\beta_{\min}\}$.
\ENDFOR
\UNTIL{the common-rate gain of a sweep is below $\epsilon$ or $I_{\max}$ sweeps are reached}
\end{algorithmic}
\begin{tikzpicture}[remember picture,overlay,line width=0.5pt,>={Stealth[length=3.2pt,width=2.6pt]}]
\draw[->] ([xshift=-1pt]lpAe) -- ++(-4.5pt,0) |- ([xshift=-1pt]lpA);
\draw[->] ([xshift=-1pt]lpBe) -- ++(-4.5pt,0) |- ([xshift=-1pt]lpBe |- lpB);
\draw[->] ([xshift=-1pt]lpCe -| lpC) -- ++(-4.5pt,0) |- ([xshift=-1pt]lpC);
\end{tikzpicture}
\end{algorithm}
Algorithm~\ref{alg:mm} summarizes the framework; it terminates when a sweep raises the common rate by less than a tolerance $\epsilon>0$ or after $I_{\max}$ sweeps. The common rate is nondecreasing: in (P-W), and in (P-$\theta_r$) with $\beta=1$, the incumbent with common rate $t^0$ is feasible, and by \eqref{eq:wmmse} and \eqref{eq:major} the surrogate constraints imply the true ones, so the optimal solution attains a true common rate of at least $t^0$; trials with $\beta<1$ are accepted only if they are nondecreasing. Since the rate is bounded for finite channels and power and positive noise, the sequence of common rates converges. Because the max--min constraints are coupled, the limit need not be a KKT point of (P1)~\cite{Razaviyayn2013BSUM}. With $\T_{r,\bar r}\vect\Theta_{\bar r}\G_{\bar r}$ precomputed, forming \eqref{eq:affine}--\eqref{eq:pd} costs $O(N_1N_2M+KN_1N_2+K^2M(N_1+N_2)+DK(N_1^2+N_2^2))$ per sweep, and an interior-point iteration for (P-$\theta_r$) costs $O(N_r^3+DN_r^2)$. By contrast, lifted SDR costs on the order of $(N_r+1)^{4.5}$ per solve.

\begin{figure*}[t]
\centering
\begin{minipage}[t]{0.24\textwidth}\centering
\includegraphics[width=\linewidth]{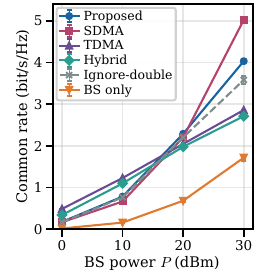}
\caption{Common rate versus BS power.}\label{fig:power}
\end{minipage}\hfill
\begin{minipage}[t]{0.24\textwidth}\centering
\includegraphics[width=\linewidth]{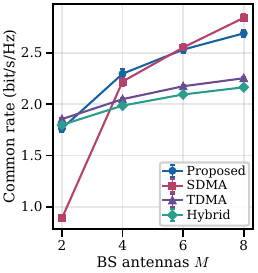}
\caption{Common rate versus BS antennas at 20~dBm.}\label{fig:antennas}
\end{minipage}\hfill
\begin{minipage}[t]{0.24\textwidth}\centering
\includegraphics[width=\linewidth]{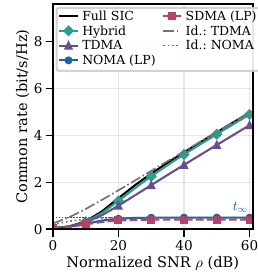}
\caption{Normalized rank-one reference for $G=2$.}\label{fig:rank}
\end{minipage}\hfill
\begin{minipage}[t]{0.24\textwidth}\centering
\includegraphics[width=\linewidth]{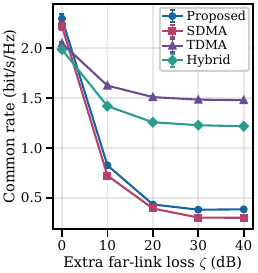}
\caption{Common rate versus far-link loss $\zeta$ at 20~dBm.}\label{fig:block}
\end{minipage}
\end{figure*}
\section{Rank-One Cascades: Ceiling and Orthogonal Dominance}
In the \emph{strict cascade}, only the route BS$\to$RIS~1$\to$RIS~2$\to k$ remains, i.e., $\G_2=\vect 0$ and $\vect f_{1,k}=\vect 0$. The stacked channel $\mathbf H=[\vect h_1,\ldots,\vect h_K]^T$ then becomes
\begin{equation}\label{eq:H}
\mathbf H=\mathbf F_2\vect\Theta_2\T_{2,1}\vect\Theta_1\G_1,\quad\rank(\mathbf H)\le\rank(\T_{2,1}),
\end{equation}
where $\mathbf F_2=[\vect f_{2,1},\ldots,\vect f_{2,K}]^T$. Since a far-field LoS inter-RIS link is essentially rank one~\cite{han,Han2022DoubleIRSLoS}, we take $\rank(\T_{2,1})=1$, so that, for any $M$ and any RIS phases, $\vect h_k^T=c_k\vect e^T$ for a common direction $\vect e\in\C^M$ with $\|\vect e\|=1$, which depends on $\vect\Theta_1$, and scalars $c_k$, which are nonzero for generic phases. Without loss of generality, let $\sigma^2=1$, let $\rho=P$ denote the normalized transmit SNR, and let $\omega_k=|c_k|^2$, so that user $k$ experiences the SNR $\omega_k\rho$.

\subsection{Ceiling of Fixed-Pair NOMA}
Let $\psi_i=|\vect e^T\vect w_i|^2$ denote the stream powers, $\Psi_g=\psi_{k_g^{\rm w}}+\psi_{k_g^{\rm s}}$, $\Psi_{-g}=\sum_{g'\ne g}\Psi_{g'}$, and $\bar\gamma=2^t-1$ the SINR target. With perfect SIC, the strong-user constraints $\gamma_g^{\rm s\to s}\ge\bar\gamma$ in \eqref{eq:sinr_ss} and $\gamma_g^{\rm s\to w}\ge\bar\gamma$ in \eqref{eq:sinr_sw} read
\begin{equation}\label{eq:r1cons}
\begin{split}
\psi_{k_g^{\rm s}}&\ge\bar\gamma\big(\Psi_{-g}+\omega_{k_g^{\rm s}}^{-1}\big),\\
\psi_{k_g^{\rm w}}&\ge\bar\gamma\big(\psi_{k_g^{\rm s}}+\Psi_{-g}+\omega_{k_g^{\rm s}}^{-1}\big).
\end{split}
\end{equation}
Since the noise terms are positive, \eqref{eq:r1cons} implies $\Psi_g>[(1+\bar\gamma)^2-1]\Psi_{-g}$. Summing over $g$ and using $\sum_g\Psi_{-g}=(G-1)\sum_g\Psi_g$ yields $[(1+\bar\gamma)^2-1](G-1)<1$, so that, for $G\ge2$, the optimal common rate $t^\star(\rho)$ of (P1) satisfies
\begin{equation}\label{eq:ceiling}
t^\star(\rho)<t_\infty=\tfrac12\log_2\tfrac{G}{G-1}.
\end{equation}
Equal pair powers with tight constraints approach $t_\infty$ as $\rho\to\infty$. The ceiling \eqref{eq:ceiling} is independent of $\{\omega_k\}$, $M$, $N_r$, and $\vect\Theta_r$.

\subsection{Comparison With Orthogonal Access}
For identical gains, normalized to $\omega_k=1$, symmetry and tight constraints at full power yield the exact finite-SNR rate
\begin{equation}\label{eq:tnoma}
t_{\rm NOMA}(\rho)=\tfrac12\log_2\!\Big(1+\frac{\rho}{G+(G-1)\rho}\Big),
\end{equation}
whereas spatial-division multiple access (SDMA), which treats all other streams as noise, achieves $t_{\rm SDMA}=\log_2[1+\rho/(K+(K-1)\rho)]$, and orthogonal multiple access (OMA) realized by TDMA achieves
\begin{equation}\label{eq:toma}
t_{\rm OMA}(\rho)=K^{-1}\log_2(1+\rho).
\end{equation}
Since the received signals are then identical up to a phase rotation, each receiver can decode every message, so the sum rate is at most $\log_2(1+\rho)$~\cite{Cover2006}; TDMA attains this bound, and \eqref{eq:toma} is therefore the largest common rate of any scheme. Moreover, \eqref{eq:tnoma} gives $2^{2t_{\rm NOMA}}=G(1+\rho)/(1+(G-1)(1+\rho))$, the weighted harmonic mean of $1$ and $1+\rho$ with weights $\frac{G-1}{G}$ and $\frac1G$, whereas $2^{2t_{\rm OMA}}=(1+\rho)^{1/G}$ is their weighted geometric mean. The geometric mean strictly exceeds the harmonic mean for $\rho>0$; hence, for $G\ge2$, $t_{\rm NOMA}(\rho)<t_{\rm OMA}(\rho)$ at every SNR. For unequal gains, superposition coding with full SIC in increasing-gain order achieves the capacity of this degraded broadcast channel~\cite{Cover2006}, and hybrid NOMA--TDMA, which serves one pair in each of $G$ equal slots with the split $\psi_{k_g^{\rm s}}=\sqrt\rho$ and $\psi_{k_g^{\rm w}}=\rho-\sqrt\rho$, has a common rate that grows without bound, since all three SINRs of the pair scale as $\sqrt\rho$. Hence, the ceiling stems from the fixed-pair decoding structure rather than from the channel, and rank-one cascades call for orthogonal, hybrid, or full-SIC access.
\section{Numerical Results}
\subsection{Simulation Setup and Benchmarks}
In a geometry adapted from~\cite{zheng}, the BS, RIS~1, and RIS~2 are located at $(0,0)$, $(2,4)$, and $(60,4)$~m, and users 1 to 4 at $(54,-3)$, $(58,0)$, $(66,-3)$, and $(62,0)$~m, with $(k_1^{\rm w},k_1^{\rm s},k_2^{\rm w},k_2^{\rm s})=(1,2,3,4)$, so that the far user of each pair is weak. All arrays are half-wavelength uniform linear arrays. In \eqref{eq:link}, $C_0=-30$~dB, the near and inter-RIS links have $\alpha=2.2$ and $\kappa=10$~dB, the far links have $\alpha=3$, and $\zeta=0$~dB by default. Moreover, $\sigma^2=-94$~dBm (3.5~GHz carrier, 20~MHz, 7-dB noise figure), $M=K=4$, and $N_1=N_2=32$. Algorithm~\ref{alg:mm} uses $\rho_W=\rho_\theta=10^{-6}$, $\Delta=\pi/3$, $\beta_{\min}=1/64$, $L_{\min}=10^{-12}$, $\epsilon=10^{-5}$~bit/s/Hz, and $I_{\max}=400$, and all SOCPs are solved by the Clarabel conic solver. Each point averages 100 channel realizations (50 in the sweeps over $M$, $\zeta$, and $N_r$), and all $\pm$ values denote 95\% confidence intervals (CIs).

All benchmarks use the same channels. In SDMA, each user decodes only its own stream. In TDMA, both RISs are reconfigured in every slot, and user $k$ is served with full power for the time fraction $\tau_k=t/R_k$, where $t=(\sum_k1/R_k)^{-1}$ and $R_k$ is its single-user rate~\cite{Chen2023WPMEC}; hybrid NOMA--TDMA serves one pair per slot. The ignore-double design is optimized with $\T_{2,1}=\vect 0$ and evaluated on the true channel. The ablations are the plain-majorizer variant ($\beta=1$), a single RIS with $N_1+N_2$ elements at either site, and relaxed SIC, which omits the decoders $(k_g^{\rm s},k_g^{\rm w})$. WMMSE--SDR, adapted from~\cite{yangfair,mu}, replaces (P-$\theta_r$) with its lifted semidefinite relaxation and Gaussian randomization.

\subsection{Comparison of Access Schemes}
As shown in Fig.~\ref{fig:power}, no access scheme is superior at all powers. At 0 and 10~dBm, TDMA achieves 0.489 and 1.231~bit/s/Hz, compared with 0.179 and 0.785~bit/s/Hz for the proposed design, because each TDMA slot exploits the full aperture gain for one user~\cite{Chen2023WPMEC,Zheng2020NOMAorOMA}. At 20~dBm, the proposed design performs best, with paired gains of $0.087\pm0.031$~bit/s/Hz over SDMA and $0.242\pm0.026$~bit/s/Hz over TDMA (Table~\ref{tab:results}). At 30~dBm, SDMA achieves 5.02~bit/s/Hz, compared with 4.03~bit/s/Hz for the proposed design, because four antennas suffice to separate four users. Fig.~\ref{fig:antennas} shows that, for $M=2$, NOMA doubles the rate of SDMA but remains slightly below TDMA, whereas SDMA matches or exceeds NOMA for $M\ge6$, which is consistent with~\cite{Clerckx2021NOMA,Mao2018RSMA}.

\begin{table}[t]
\centering\footnotesize\setlength{\tabcolsep}{3pt}
\caption{Common Rate, Paired Difference $\Delta t$, and Solver Time per Design at 20~dBm (bit/s/Hz, 100 Realizations)}\label{tab:results}
\begin{tabular}{lccc}\toprule
Scheme & Rate (95\% CI) & $\Delta t$ (95\% CI) & Time (s)\\\midrule
Proposed & $2.290\pm0.027$ & -- & 2.14\\
Plain majorizer ($\beta=1$) & $2.032\pm0.034$ & $-0.258\pm0.028$ & 2.22\\
Ignore-double design & $2.203\pm0.033$ & $-0.087\pm0.028$ & 1.96\\
Single RIS, BS site$^\ddagger$ & $1.813\pm0.022$ & $-0.477\pm0.034$ & 1.30\\
Single RIS, user site$^\ddagger$ & $1.197\pm0.014$ & $-1.093\pm0.027$ & 1.05\\
Relaxed SIC (supported) & $0.965\pm0.073$ & $-1.325\pm0.072$ & 1.34\\
SDMA & $2.203\pm0.026$ & $-0.087\pm0.031$ & 0.94\\
TDMA, per-slot RIS & $2.048\pm0.006$ & $-0.242\pm0.026$ & 1.34\\
WMMSE--SDR$^\dagger$ & $2.246\pm0.078$ & $-0.071\pm0.052$ & 522\\
\midrule
\multicolumn{4}{p{0.96\columnwidth}}{\scriptsize $^\dagger$10 realizations, 40-sweep cap; $\Delta t$ paired on these channels (proposed: 2.317). $^\ddagger$One 64-element surface. SDMA and ignore-double rates: 2.2028 and 2.2033.}\\
\bottomrule
\end{tabular}
\end{table}

\subsection{Ablations, Convergence, and Complexity}
The double reflection carries only 0.3\% of the received power at 20~dBm, and removing $\T_{2,1}$ from the physical channel leaves the rate unchanged. Nevertheless, the ignore-double design falls below the proposed design on the true channel by $0.087\pm0.028$ and $0.451\pm0.099$~bit/s/Hz at 20 and 30~dBm, respectively, which we attribute to the unmodeled route perturbing interference suppression. The relaxed-SIC design attains 2.490~bit/s/Hz on its relaxed model but only 0.965~bit/s/Hz under the true SIC constraints, and all 100 of its designs violate an omitted decoder; hence, the SIC constraints in (P1) are indispensable. For $N_r=8$ to 64, the proposed rate grows from 0.682 to 3.358~bit/s/Hz, and SDMA overtakes it for $N_r\ge48$. For $\eta=0.1$ at 20~dBm, the design optimized with \eqref{eq:sinr_ss} attains 1.768~bit/s/Hz, whereas the perfect-SIC design evaluated under the same residual attains 1.212~bit/s/Hz. Curvature backtracking mitigates the slow progress of the plain majorizer, which attains only 2.032~bit/s/Hz after 400 sweeps, whereas the proposed design requires 279 sweeps on average. WMMSE--SDR progresses faster per sweep but requires 522~s of solver time per run, whereas the angular design requires 2.5~s on these 10 realizations and attains 2.317~bit/s/Hz, compared with 2.246~bit/s/Hz. One angular update requires 2.1~ms for $N_r=32$ and 3.1~ms for $N_r=64$, compared with 4.9 and 148~s for one lifted SDR update.

\subsection{Rank-One Cascades and Blockage}
In Fig.~\ref{fig:rank}, all curves except the two gray curves labeled ``Id.'' (identical gains) use the unequal gains $\vect\omega=(0.04,1,0.16,0.64)$, and fixed-pair NOMA and SDMA are computed by minimum-power LPs that do not use \eqref{eq:tnoma}. For $G=2,3,4$, these LPs reproduce \eqref{eq:tnoma} and \eqref{eq:toma} to machine precision, which confirms Section~IV-B. For unequal gains, fixed-pair NOMA approaches $t_\infty=0.5$~bit/s/Hz, whereas TDMA exceeds this value at 13.6~dB. Fig.~\ref{fig:block} shows the same behavior in the physical deployment, where a large $\zeta$ approaches the strict cascade and $\mathbf H$ becomes strongly rank deficient, though not exactly rank one because $\T_{2,1}$ is Rician. Fixed-pair NOMA then plateaus near 0.38~bit/s/Hz and SDMA near 0.30~bit/s/Hz, whereas TDMA and hybrid NOMA--TDMA maintain 1.48 and 1.22~bit/s/Hz, respectively.

\section{Conclusion}
This paper has studied SIC-constrained max--min beamforming for downlink NOMA aided by two cooperating RISs. The proposed WMMSE and angular MM framework guarantees a nondecreasing common rate with exactly unit-modulus coefficients at a per-update cost orders of magnitude below that of lifted SDR. The analysis has shown that fixed-pair NOMA saturates under rank-one cascades and, for identical gains, is outperformed by TDMA. In the considered deployment, NOMA performs best only at moderate SNR with $M=K$, $N_r\le32$, and dominant single reflections, whereas per-slot TDMA prevails in the power-limited and cascade-dominated regimes, and SDMA prevails at high SNR or with more antennas or elements. Future work will address adaptive access-mode selection, imperfect CSI, and calibrated surface responses.

\end{document}